\RequirePackage{iftex}
\ifptex
  \documentclass[dvipdfmx,11pt,a4paper]{article}
\else
  \documentclass[11pt,a4paper]{article}
\fi
\usepackage[width=156mm,top=27mm,bottom=27mm,footskip=13mm]{geometry}
\ifptex
  \usepackage[T1]{fontenc}
  \usepackage{lmodern}
\else
  \usepackage{fontspec}
\fi
\usepackage{amsmath,amssymb,graphicx,booktabs,array,caption}
\ifptex
  \usepackage[hidelinks]{hyperref}
  \usepackage{pxjahyper}
\else
  \usepackage[unicode,hidelinks]{hyperref}
\fi
\hypersetup{pdfauthor={Yoshiki Matsuoka},pdftitle={A pseudoscalar top coupling near the top pair threshold}}
\usepackage{placeins}
\renewcommand{\baselinestretch}{1.04}
\newcommand{\GeV}{\,\mathrm{GeV}}
\newcommand{\TeV}{\,\mathrm{TeV}}
\newcommand{\ecm}{\,e\,\mathrm{cm}}
\newcommand{\ttb}{t\bar t}
\newcommand{\bmm}{B_s^0\to\mu^+\mu^-}
\newcommand{\ya}{y^P_{\phi_a tt}}

\newcommand{\diag}{\operatorname{diag}}
\newcommand{\re}{\operatorname{Re}}
\newcommand{\im}{\operatorname{Im}}
\newcommand{\arxiv}[2]{\href{https://arxiv.org/abs/#1}{arXiv:#1} [#2]}
\newcommand{\myname}{Yoshiki Matsuoka}
\newcommand{\affiliation}{Nature and Environment, Faculty of Liberal Arts, The Open University of Japan, Chiba 261-8586, Japan}
\newcommand{\contact}{machia1805@gmail.com}
\newcommand{\reportnumber}{OUJ-FTC-29}
\begin{document}
\thispagestyle{empty}
\noindent\textbf{\reportnumber}\par
\vspace*{13mm}
\begin{center}
{\LARGE\bfseries A pseudoscalar coupling to the top quark\\[4pt] near the $\boldsymbol{t\bar t}$ threshold in a model with\\[4pt] a complex singlet and a vector-like quark\par}
\vspace{12mm}
{\large\myname\par}
\vspace{4mm}{\itshape\affiliation\par}
\vspace{13mm}
\textbf{Abstract}
\end{center}
\begin{quotation}
We consider the possibility that an elementary spin-zero particle exists in the vicinity of the $\ttb$ threshold. A complex scalar singlet $S$ and an $SU(2)_L$ singlet vector-like quark $T$ are introduced into the Standard Model. We assume that only $T$ couples to $S$ in the original Yukawa interaction.

For a $345\GeV$ state $\phi_a$ composed predominantly of the imaginary part of $S$, we find that the pseudoscalar coupling $|\ya|$ induced by $t$--$T$ mixing can be as large as a few times $10^{-3}$ in our numerical examples. A coupling of this size is consistent with electroweak precision data, the branching ratio of $\bmm$ and the bound on the electron electric dipole moment. The coupling involves the product of the left- and right-handed $t$--$T$ mixing matrix elements. Since $t_R$ and $T_R$ have the same gauge quantum numbers, the right-handed mixing angle drops out of the weak currents. Moreover, the pseudoscalar coupling can remain nonzero in the $CP$-conserving limit. The bound on the electron electric dipole moment therefore cannot be translated directly into an upper bound on $|\ya|$.
\end{quotation}
\vfill
\noindent Email:\enspace\href{mailto:\contact}{\contact}\par
\clearpage
\section{Introduction}
The CMS and ATLAS Collaborations have reported an enhancement in the invariant mass distribution of a top and an anti-top quark near threshold~\cite{CMSth,ATLASth}. In this region the two quarks move slowly in their rest frame. The attractive QCD interaction in the color singlet channel becomes important, and a pseudoscalar toponium contribution is expected. We consider the possibility that an elementary pseudoscalar also exists in this mass region.

In a previous paper~\cite{YM}, we considered a mixing between an elementary field and the toponium state $\eta_t$. There we introduced a Yukawa interaction of the elementary field with the top quark. If the elementary field is a gauge singlet, a renormalizable Yukawa interaction of this field with $\bar Q_{3L}t_R$ alone is forbidden by gauge invariance. In the present paper we study the origin and magnitude of this coupling.

For this purpose we introduce a vector-like quark (VLQ) with charge $2/3$ in addition to a complex scalar singlet. Related models with a singlet scalar and a VLQ have been studied in Refs.~\cite{Dolan,Multi}. In our case the imaginary part of the singlet couples to the VLQ. On diagonalizing the quark mass matrix, we obtain the desired coupling to the top quark. The right-handed top quark and the right-handed VLQ have the same gauge quantum numbers. The rotation between them drops out of the neutral gauge current, whereas it remains in the Yukawa interaction. This difference is particularly useful in comparing the flavor and electric dipole moment (EDM) constraints.

We take $345\GeV$ as a representative mass close to $2m_t$. The observed enhancement alone cannot fix the mass of an elementary particle. To obtain the $\ttb$ spectrum we would have to include the production amplitude, the finite top width and the interference with the QCD amplitude in the same partial wave~\cite{interference}. In the present paper we determine the coupling which enters such a calculation.

The paper is organized as follows. In Sec.~\ref{sec:model} we introduce the model and derive the pseudoscalar coupling. In Sec.~\ref{sec:weak} we discuss the constraints from the weak interaction. Section~\ref{sec:edm} is devoted to the EDMs. We give our numerical results in Sec.~\ref{sec:results} and summarize them in Sec.~\ref{sec:last}. Appendices~\ref{app:scalar}--\ref{app:dip} give the scalar potential, the loop functions and a numerical check.

\section{The model and the top Yukawa interaction}\label{sec:model}
\subsection{A complex singlet and a vector-like quark}
In addition to the Standard Model (SM) particles, we introduce $T_L,T_R\sim({\bf3},{\bf1})_{2/3}$ and $S\sim({\bf1},{\bf1})_0$ under $SU(3)_c\times SU(2)_L\times U(1)_Y$. We consider the case in which $T$ mixes only with the top quark. Taking $\widetilde H=i\sigma_2 H^*$, we write
\begin{align}
-\mathcal L_Y={}&y_t\bar Q_{3L}\widetilde Ht_R^{(0)}
 +y_{tT}\bar Q_{3L}\widetilde HT_R^{(0)}
 +\mu_T\bar T_L^{(0)}t_R^{(0)}\notag\\
 &+(M_0+y_TS)\bar T_L^{(0)}T_R^{(0)}+\mathrm{h.c.}\label{eq:L}
\end{align}
The superscript $(0)$ denotes the interaction basis. Equation~\eqref{eq:L} specifies our choice of Yukawa couplings. In particular we do not add independent couplings of $S^*$ to the quarks. We choose a real vacuum expectation value (VEV) for $S$ and put
\begin{equation}
 H^0=\frac{v+h_0}{\sqrt 2},\qquad S=\frac{f+s_0+ia_0}{\sqrt 2},\qquad v=246\GeV .
\end{equation}
The scalar potential is given in Appendix~\ref{app:scalar}. In general the three real fields mix. We denote the mass eigenstates by $\phi_k=R_{kh}h_0+R_{ks}s_0+R_{ka}a_0$, where $R$ is a real orthogonal matrix. We use the ordering $(h_{125},\phi_s,\phi_a)$ and require $R_{aa}^2\geq 1/2$ for the state of mass $345\GeV$. In the presence of $CP$ violation, $\phi_a$ is not necessarily a $CP$ eigenstate.

\subsection{\texorpdfstring{Mixing between $t$ and $T$}{Mixing between t and T}}
From Eq.~\eqref{eq:L} we obtain the quark mass matrix
\begin{equation}
 {\cal M}=\begin{pmatrix}a&b\\ \mu_T&D\end{pmatrix},
 \qquad a=\frac{y_tv}{\sqrt2},\quad b=\frac{y_{tT}v}{\sqrt2},\quad
 D=M_0+\frac{y_Tf}{\sqrt2} .\label{eq:M}
\end{equation}
We define $U_L$ and $U_R$ by $U_L^\dagger{\cal M}U_R=\diag(m_t,M_T)$, with $0<m_t<M_T$, and $F^{(0)}_{L,R}=U_{L,R}F_{L,R}$ for $F=(t,T)^T$. Hereafter $s_{L,R}=\sin\theta_{L,R}=|(U_{L,R})_{2t}|$ and $c_{L,R}=\cos\theta_{L,R}\geq0$. For complex parameters we retain the matrices themselves. Putting $A=|a|^2+|b|^2$, $B=|\mu_T|^2+|D|^2$ and $C=a\mu_T^*+bD^*$, we have
\begin{align}
 m_{t,T}^2&=\frac12\left[A+B\mp\sqrt{(B-A)^2+4|C|^2}\right],\\
 s_L^2&=\frac12\left[1-\frac{B-A}{\sqrt{(B-A)^2+4|C|^2}}\right],\\
 A&=m_t^2c_L^2+M_T^2s_L^2,\qquad |aD-b\mu_T|^2=m_t^2M_T^2.\label{eq:det}
\end{align}
Consequently one cannot specify $M_T$, $f$, the two mixing angles and all the original Yukawa couplings independently. An example of reconstructing the original parameters is given below.

\subsection{The pseudoscalar coupling to the top quark}
In $-\mathcal L_Y$ the field $a_0$ appears only in the term $i(y_T/\sqrt2)a_0\bar T_L^{(0)}T_R^{(0)}+\mathrm{h.c.}$ Extracting the coefficient of $\bar t_Lt_R$ in the mass eigenstate basis, we find
\begin{equation}
 z_t\equiv\frac{y_T}{\sqrt2}(U_L)_{2t}^*(U_R)_{2t},\qquad
 (Y_{s_0})_{tt}=z_t,\qquad (Y_{a_0})_{tt}=iz_t .
\end{equation}
On the other hand, the matrix coupling to $h_0$ in the original basis is $P\mathcal M/v$, where $P=\diag(1,0)$. Consequently $(Y_{h_0})_{tt}=m_tc_L^2/v$ is real even if the elements of $\mathcal M$ are complex. In the mass eigenstate basis we have
\begin{align}
 -\mathcal L_\phi&=\sum_{k,i,j}\phi_k\bar F_i
 [(Y_k)_{ij}P_R+(Y_k)_{ji}^*P_L]F_j,\qquad P_{R,L}=\tfrac12(1\pm\gamma_5),\\
 (Y_k)_{tt}&=R_{kh}\frac{m_t}{v}c_L^2+(R_{ks}+iR_{ka})z_t .\label{eq:Y}
\end{align}
Writing the diagonal vertex as $y^S_{\phi_ktt}+iy^P_{\phi_ktt}\gamma_5$, we obtain the following relation,
\begin{equation}
 \boxed{\displaystyle \ya=R_{as}\im z_t+R_{aa}\re z_t,\qquad
 |\ya|\leq\frac{|y_T|}{\sqrt2}s_Ls_R\sqrt{1-R_{ah}^2}.}\label{eq:bound}
\end{equation}
The inequality follows from $R_{as}^2+R_{aa}^2=1-R_{ah}^2$. Increasing the doublet component alone does not give a large $\ya$. For example, when all parameters are real and $\phi_a=a_0$, we have $|y^P_{a_0tt}|=|y_T|s_Ls_R/\sqrt2$. The EDM induced by this sector vanishes in the same limit, since both $a_0$ and $\bar t i\gamma_5 t$ are $CP$ odd.

An example of a rephasing invariant in the basis of Eq.~\eqref{eq:L} is $I_M=|y_T|^2\im(M_0^*\mu_T y_{tT}y_t^*)$. The phases of the scalar potential can provide other sources of $CP$ violation.

\subsection{An example with a fixed left-handed mixing angle}
We vary $f$ while keeping the coupling of $h_0$ to the top quark fixed. As an example we take $m_t=173\GeV$, $M_T=1.6\TeV$, $M_0=100\GeV$, $y_T=1$ and $y_t=\widehat y_{h_0tt}\equiv\sqrt2 m_tc_L^2/v=0.99$. The last equality fixes $\theta_L=0.067679$. For positive $a,D,\mu_T$ and $b=|b|e^{i\delta}$, Eq.~\eqref{eq:det} gives
\begin{equation}
 \mu_T^2=B-D^2,\quad |b|^2=A-a^2,\quad
 \cos\delta=\frac{a^2D^2+|b|^2\mu_T^2-m_t^2M_T^2}{2aD|b|\mu_T},
\end{equation}
where $B=m_t^2s_L^2+M_T^2c_L^2$. We take $\sin\delta>0$. For $f=2\TeV$ we obtain $y_{tT}=-0.121989+0.613649\,i$. Table~\ref{tab:example} shows that $y^P_{a_0tt}$ changes by nearly a factor of eight, although the gauge contributions in Sec.~\ref{sec:weak} are unchanged. These are examples for $a_0$ before imposing the phenomenological conditions.
\begin{table}[htbp]\centering
\caption{Dependence of the couplings of $a_0$ on $f$ for fixed $m_t$, $M_T$ and $\theta_L$. We take $y^S_{a_0tt}=-\im z_t$ and $y^P_{a_0tt}=\re z_t$.}\label{tab:example}
\begin{tabular}{ccrrr}\toprule
$f$ [TeV]&$\mu_T$ [TeV]&$y_{tT}$&$y^P_{a_0tt}$&$y^S_{a_0tt}$\\\midrule
1.4&1.16638&$-0.33183+0.53041\,i$&0.018249&$-0.029939$\\
1.6&1.01595&$-0.25920+0.56944\,i$&0.012200&$-0.027996$\\
1.8&0.81478&$-0.19201+0.59547\,i$&0.006965&$-0.023479$\\
2.0&0.50556&$-0.12199+0.61365\,i$&0.002316&$-0.015013$\\\bottomrule
\end{tabular}\end{table}
\FloatBarrier

With $f=2\TeV$ and $\widehat y_{h_0tt}=0.99$ fixed, increasing the input $y_t$ by 1\% and 5\% and reconstructing $b$ gives $|y^P_{a_0tt}|=0.003127$ and $0.006449$, respectively. Thus the original Yukawa coupling can vary even when the coupling obtained after diagonalization is fixed.

\section{Constraints on the left-handed mixing angle}\label{sec:weak}
In the left-handed neutral current the weak isospin matrix is $X/2$, where $X=U_L^\dagger P U_L$. In the charged current we can choose phases such that $V_{tq}=c_L V_{tq}^{(0)}$ and $V_{Tq}=s_L V_{tq}^{(0)}$ for $q=d,s,b$. The right-handed neutral current is proportional to $U_R^\dagger{\bf1}U_R={\bf1}$, and there is no right-handed charged current. This explains why $\theta_R$ does not appear explicitly in either of the following calculations.

\subsection{The oblique parameters}
We consider a heavy $T$ with small left-handed mixing. Having checked separately that the scalar contribution is sufficiently small compared with the VLQ contribution in the region of interest, we retain the latter in the oblique parameters. This approximation concerns the vacuum polarizations only. Scalar mixing is kept in the Yukawa couplings and in the EDM calculation.

Subtracting the SM result with the same top mass and taking $m_b=0$, we obtain~\cite{chen,belfatto}
\begin{align}
 \Delta T&=\frac{3s_L^2}{16\pi s_W^2M_W^2}
 [M_T^2-m_t^2-c_L^2\Theta(m_t^2,M_T^2)],\label{eq:T}\\
 \Delta S&=-\frac{s_L^2}{6\pi}[\ln r+c_L^2 B(r)],\qquad
 \Delta U=\frac{s_L^2}{6\pi}[3\ln r+c_L^2 B(r)],\\
 \Theta(x,y)&=x+y-\frac{2xy}{x-y}\ln\frac{x}{y},\qquad r=M_T^2/m_t^2,\notag\\
 B(r)&=\frac{5(r^2+1)-22r}{(r-1)^2}
 -\frac{3(r+1)(r^2-4r+1)}{(r-1)^3}\ln r .\notag
\end{align}
Here $s_W^2=1-M_W^2/M_Z^2$, $M_W=80.379\GeV$ and $M_Z=91.1876\GeV$. Expanding the square bracket in Eq.~\eqref{eq:T} for $r\gg1$, we obtain $s_L^2 M_T^2 +m_t^2[2c_L^2\ln r-(1+c_L^2)]+O(m_t^2\ln r/r)$. Hence a term of order $s_L^4 M_T^2$ in $\Delta T$ can be relevant for large $M_T$. We use the unexpanded expressions in the numerical calculation.

We compare $\boldsymbol\Delta=(\Delta S,\Delta T,\Delta U)^T$ with the three-parameter fit~\cite{PDG}. For $V_{ij}=\sigma_i\rho_{ij}\sigma_j$ we require
\begin{align}
 \chi^2_{\rm EW}&=(\boldsymbol\Delta-\boldsymbol\mu)^TV^{-1}
 (\boldsymbol\Delta-\boldsymbol\mu)\leq 7.8147,\label{eq:EW}\\
 \boldsymbol\mu&=(0.018,0.040,-0.013)^T,\quad
 \boldsymbol\sigma=(0.095,0.120,0.086)^T,\notag\\
 \rho&=\begin{pmatrix}1&0.91&-0.66\\0.91&1&-0.88\\-0.66&-0.88&1\end{pmatrix}.\notag
\end{align}
This gives a pointwise 95\% confidence region for three oblique parameters. Vertex corrections such as those to $Zb\bar b$ would enter a more general electroweak fit.

\subsection{The decay \texorpdfstring{$\boldsymbol{\bmm}$}{Bs → μ+μ−}}
\begin{figure}[htbp]\centering
\includegraphics[width=\linewidth]{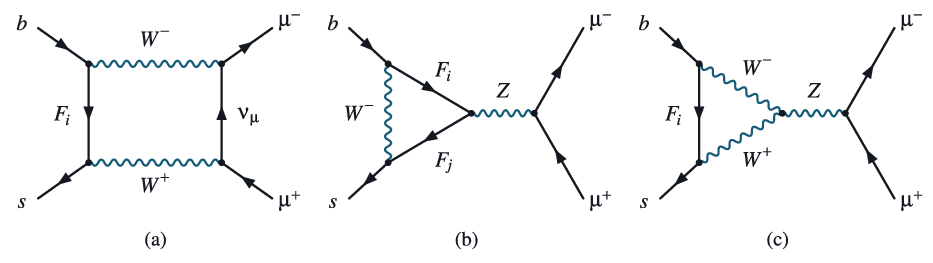}
\caption{Contributions to $b\to s\mu^+\mu^-$. (a) The $W$ box. (b) and (c) The $Z$ penguins with the $Z$ coupled to a quark and to a $W$, respectively. $F_i,F_j=t,T$ and $i\ne j$ is allowed in (b). The drawings indicate the topologies. The loop functions include the gauge completion.}\label{fig:flavor}
\end{figure}

In $\bmm$, the $Z$ penguin and the $W$ box give $C_0$ and $B_0$, respectively, in the short-distance function $Y_0=C_0-B_0$~\cite{IL,picek}. Representative diagrams are shown in Fig.~\ref{fig:flavor}. We retain the axial-vector operator $O_{10}=(\bar s\gamma_\mu P_L b)(\bar\mu\gamma^\mu\gamma_5\mu)$ and use the time-integrated branching ratio as our flavor constraint.\footnote{Given the reported $2.6$--$2.7\sigma$ deviations from SM predictions, we omit $P'_5$ in $B^0\to K^{*0}\mu^+\mu^-$ (the $4$--$6$ and $6$--$8\GeV^2$ bins in $q^2$)~\cite{GR,Kstar}, the partial branching ratio of $B^+\to K^+\mu^+\mu^-$ ($15<q^2<22\GeV^2$)~\cite{Kmu,HP} and the branching ratio of $B^+\to K^+\nu\bar\nu$~\cite{Belle} from our constraints.}

Taking account of the charged current alone, we obtain $c_L^2Y_0(x_t)+s_L^2Y_0(x_T)$ in place of $Y_0(x_t)$. The mixing also modifies the $Z$ coupling in Fig.~\ref{fig:flavor}(b). Factoring out $V_{tb}^{(0)}V_{ts}^{(0)*}$, we obtain~\cite{picek}
\begin{align}
 Y&=c_L^2Y_0(x_t)+s_L^2Y_0(x_T)+c_L^2s_L^2D_Z,\label{eq:Yloop}\\
 D_Z&=\mathcal C_Z(x_t,x_T)-R_Z(x_t)-R_Z(x_T),\qquad
 R_Y=\left|\frac{Y}{Y_0(x_t)}\right|^2 .\label{eq:RY}
\end{align}
Here $x_i=\bar m_i^2/M_W^2$. We put $\bar m_t=(163/172.8)m_t$ and use $M_T$ for $\bar m_T$ at this order. The loop functions are given in Appendix~\ref{app:loop}. In particular, $Y_0(x_T)$ and $R_Z(x_T)$ both contain $x_T/8$. The term proportional to $s_L^2 x_T$ cancels at order $s_L^2$.

\newpage

If scalar and pseudoscalar decay amplitudes, the primed operator and a new relative weak phase can be neglected, the time-integrated branching ratio is $R_Y$ times its SM value~\cite{Buras}. In units of $10^{-9}$ we use the LHCb result $E=3.25^{+0.26+0.13}_{-0.25-0.12}$~\cite{LHCb} and $B_{\rm SM}=3.66\pm0.14$~\cite{Beneke}. Adding the two experimental errors in quadrature on each side and averaging the widths gives $\sigma_E=0.2840$. Minimizing over the SM normalization, we obtain
\begin{equation}
 \chi^2_{B_s}(R_Y)=\frac{(3.66R_Y-3.25)^2}{0.2840^2+0.14^2R_Y^2}
 \leq 3.8415,\qquad 0.7264\lesssim R_Y\lesssim1.0596 .\label{eq:flimit}
\end{equation}
We use this interval without moving the best-fit value to the boundary $R_Y=1$. Table~\ref{tab:angles} compares the two conditions. At $M_T=2\TeV$ the upper end obtained from $\bmm$ is $0.0674$ rad, while Eq.~\eqref{eq:EW} gives $0.0857$ rad.
\begin{table}[htbp]\centering
\caption{Upper end of the interval in $|\theta_L|$ (rad) connected to zero, for $m_t=172.1\GeV$. Each row is evaluated separately before imposing the remaining conditions.}\label{tab:angles}
\begin{tabular}{lrrrrrr}\toprule
$M_T$ [TeV]&1.5&2&2.5&3&5&10\\\midrule
$\Delta S,\Delta T,\Delta U$&0.0935&0.0857&0.0803&0.0762&0.0657&0.0526\\
$\bmm$&0.0730&0.0674&0.0636&0.0607&0.0535&0.0444\\\bottomrule
\end{tabular}\end{table}
\FloatBarrier

\section{Electric dipole moments}\label{sec:edm}
\subsection{The Barr--Zee diagrams}
\begin{figure}[htbp]\centering
\includegraphics[width=\linewidth]{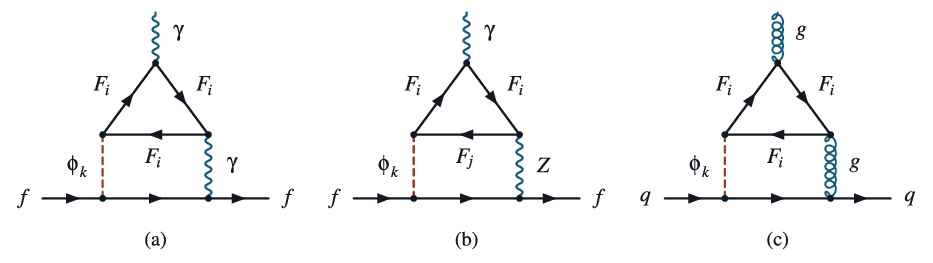}
\caption{Barr--Zee diagrams with $F_i,F_j=t,T$. The external photon in (a) and (b) gives the EDM of $f=e,q$. The external gluon in (c) gives the chromoelectric dipole moment of $q$. Only (b) can change the heavy flavor at the gauge vertex.}\label{fig:dipoles}
\end{figure}

The coupling of a neutral scalar to a light fermion $f$ is $m_fR_{kh}/v$ in the present model. Its pseudoscalar part is zero at tree level. On the other hand, a pseudoscalar coupling to $t$ or $T$ can enter through a fermion loop. We therefore consider the two-loop diagrams of the Barr--Zee type~\cite{BZ,Brod,AbeBZ,Hamaguchi} shown in Fig.~\ref{fig:dipoles}.

We define the EDM $d_f$ and the quark chromoelectric dipole moment (CEDM) $\widetilde d_q$ by
\begin{equation}
 \mathcal L_{\rm dip}=-\frac{i}{2}d_f\bar f\sigma^{\mu\nu}\gamma_5 f F_{\mu\nu}
 -\frac{i}{2}g_s\widetilde d_q\bar q\sigma^{\mu\nu}T^a\gamma_5qG^a_{\mu\nu}.
\end{equation}
For $N_c=3$, $Q_F=2/3$ and $e>0$, the photon and gluon diagrams give
\begin{align}
 {\cal A}_\gamma&=\sum_{k,i}\frac{R_{kh}\im (Y_k)_{ii}}{m_i}
 F_1\left(\frac{m_i^2}{m_k^2}\right),&
 F_1(x)&=x\int_0^1du\,\frac{\ln[u(1-u)/x]}{u(1-u)-x},\\
 \frac{d_f^\gamma}{e}&=-\frac{\alpha N_c Q_F^2Q_f}{16\pi^3}
 \frac{m_f}{v}{\cal A}_\gamma,&
 \widetilde d_q&=-\frac{\alpha_s}{32\pi^3}\frac{m_q}{v}{\cal A}_\gamma .
 \label{eq:BZ}
\end{align}
Here $m_i=m_t,M_T$ and $m_k=m_{\phi_k}$. Both expressions contain the same quantity ${\cal A}_\gamma$. If the three scalar masses were degenerate, we could take $F_1$ out of the sum over $k$. The relations $\sum_k R_{kh}R_{ks}=\sum_k R_{kh}R_{ka}=0$ would then make this amplitude vanish. In particular the EDM cannot be estimated from the size of a single $\ya$.

For the $Z\gamma$ diagram the non-diagonal elements of $X$ must be retained. For example, the combination $\im[X_{tT}(Y_k)_{Tt}]$ is independent of the phases of the two mass eigenstates. The expression used for this diagram is given in Appendix~\ref{app:loop}. Replacing the external photon in Fig.~\ref{fig:dipoles}(b) by a gluon gives zero since $\operatorname{tr}T^a=0$.

\subsection{The Weinberg operator and nucleon EDMs}
\begin{figure}[htbp]\centering
\includegraphics[width=.69\linewidth]{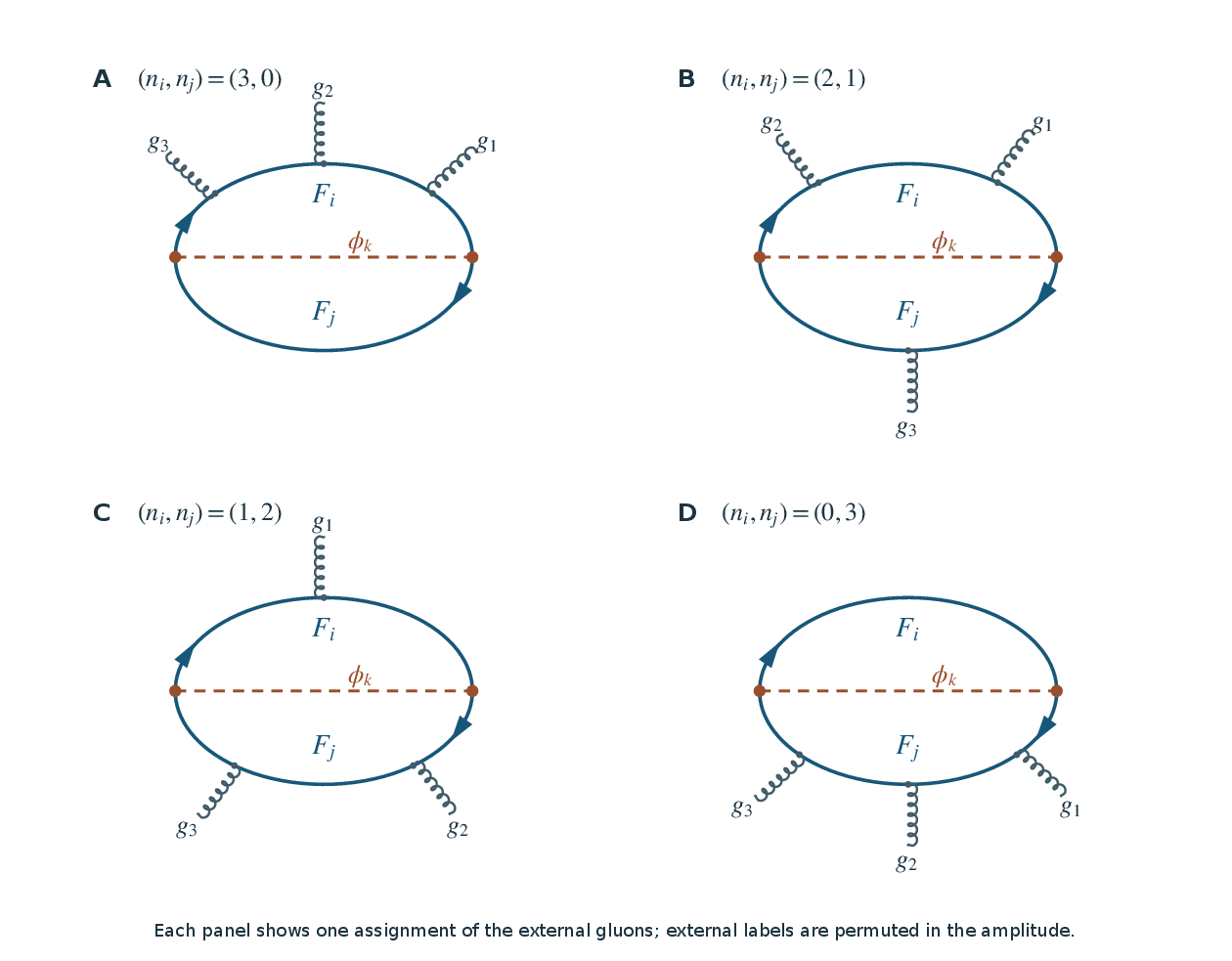}
\caption{Two-loop contributions to the Weinberg operator. $n_i$ and $n_j$ denote the numbers of external gluons attached to the $F_i$ and $F_j$ segments of the loop. The dashed line denotes a neutral scalar.}\label{fig:weinberg}
\end{figure}

We further consider the $CP$-odd three-gluon operator~\cite{Weinberg}. With $\epsilon^{0123}=+1$ and $\widetilde G^{\mu\nu}=\epsilon^{\mu\nu\rho\sigma}G_{\rho\sigma}/2$, our convention is
\begin{equation}
 {\cal L}_W=-\frac{w}{3}f^{abc}G^a_{\mu\sigma}G^b_{\nu\rho}
 g^{\rho\sigma}\widetilde G^{c,\mu\nu}.
\end{equation}
The diagrams in Fig.~\ref{fig:weinberg} allow different masses on the two fermion lines. For a color singlet scalar the matching formula of Ref.~\cite{AbeW} takes the form
\begin{align}
 w&=\frac{3g_s^3}{2(4\pi)^4}\sum_{k,i,j}m_i m_j\,
 \im[(Y_k)_{ij}(Y_k)_{ji}]\,W(m_i^2,m_j^2,m_k^2),\label{eq:w}\\
 W(a,b,c)&=\int_0^\infty dt\int_0^1dz\,
 \frac{t^2(1-z)^2}{(t+a)^4[cz+b(1-z)+tz(1-z)]}.
\end{align}
The sum is over ordered pairs. Both $(t,T)$ and $(T,t)$ occur once. Since the full mass dependence of this contribution is included, we do not add a second threshold correction from the $t$ or $T$ CEDM.

We match at $173\GeV$ and evolve the coefficients down to $2\GeV$ at leading order in QCD~\cite{Brod,QCD,GH}. The expressions for the nucleon EDMs~\cite{PQ} are given in Appendix~\ref{app:loop}.

For comparison we take~\cite{proton,neutron,electron}
\begin{equation}
 |d_p|<2.1\times10^{-25}\ecm,\quad
 |d_n|<1.8\times10^{-26}\ecm,\quad
 |d_e|<4.1\times10^{-30}\ecm .\label{eq:limits}
\end{equation}
The proton bound is inferred from $^{199}$Hg under a single-source assumption and is used only as a reference. The neutron and electron bounds are quoted at 90\% confidence level. Our calculation includes the neutral-scalar contributions specified above.
\FloatBarrier

\section{Numerical results}\label{sec:results}
\subsection{Choice of parameters}
We fix $m_{h_{125}}=125\GeV$ and $m_{\phi_a}=345\GeV$ after diagonalization. We first take the top Yukawa coupling $y_t$ as an input, as we have done for $y_T$ and $y_{tT}$. We generate 256 sets of parameters in the following ranges,
\begin{align}
 1.8&\leq f/\mathrm{TeV}\leq 7,\qquad
 80\leq M_0/\mathrm{GeV}\leq400,\qquad 0\leq\mu_T/\mathrm{GeV}\leq250,\notag\\
 0.95&\leq y_t\leq1.10,\qquad 0.50\leq\re y_T\leq1.65,\qquad |\im y_T|\leq0.50,\notag\\
 -0.15&\leq\re y_{tT}\leq0.65,\qquad |\im y_{tT}|\leq0.30 .\label{eq:scan}
\end{align}
Here $M_0,\mu_T$ and $y_t$ are real. The scalar parameters depend on $f$ as described in Appendix~\ref{app:scalar}. One set has no solution satisfying the scalar mass and state assignment conditions. We do not replace it. Of the remaining 255 sets, 175 lie in the mass range
\begin{equation}
 300\GeV\leq m_{\phi_s}\leq1000\GeV,\qquad 1.5\TeV\leq M_T\leq10\TeV .
 \label{eq:window}
\end{equation}
\newpage
\noindent We use Eq.~\eqref{eq:window} to specify the region of interest. All the calculated points are shown in the figures.

For the mixing of the scalar fields we take $\alpha_{\rm eff}=\arccos|R_{1h}|<0.30$ rad as a reference. For the Higgs coupling we compare $\kappa_t^{S,P}=(v/m_t)(\re,\im)(Y_1)_{tt}$ with the ATLAS result $\kappa_t=0.87^{+0.11}_{-0.09}$~\cite{ATLAStop}. We use twice the quoted uncertainties when $|\kappa_t^P|\leq0.01$. This fit allows independent effective loop couplings and assumes SM decay modes. For the top mass we take $172.1\pm0.6\GeV$ from cross-section measurements~\cite{PDG} and use a $2\sigma$ interval. Identifying the lighter singular value in Eq.~\eqref{eq:M} with the pole mass is a leading-order approximation.

For a singlet $T$ we use as a reference the CMS lower bound $M_T\geq1.48\TeV$ obtained for decays into $Wb$, $Zt$ and $h_{125}t$~\cite{CMST}.

\begin{table}[htbp]\centering
\caption{Numbers of points satisfying each condition separately. The last row gives their intersection. The last two columns use Eq.~\eqref{eq:window}. In the last column $y_t$ is determined from $m_t=172.1\GeV$.}\label{tab:counts}
\small
\begin{tabular}{lrrr}\toprule
Condition & All (255) & In range (175) & Fixed $m_t$ (175)\\\midrule
$S,T,U$ &254&175&175\\
$R_Y$ &249&175&175\\
$\alpha_{\rm eff}<0.30$ &254&174&174\\
$0.69\leq\kappa_t^S\leq1.09$ &255&175&175\\
$M_T\geq1.48\TeV$ &241&175&175\\
$170.9\leq m_t/\mathrm{GeV}\leq173.3$ &22&14&175\\
$d_e,d_n,d_p$ &196&144&145\\
Scalar potential and local minimum &255&175&175\\\midrule
All eight conditions &17&14&144\\\bottomrule
\end{tabular}\end{table}

\subsection{The masses and the mixing angles}
\begin{figure}[htbp]\centering
\includegraphics[width=.496\linewidth]{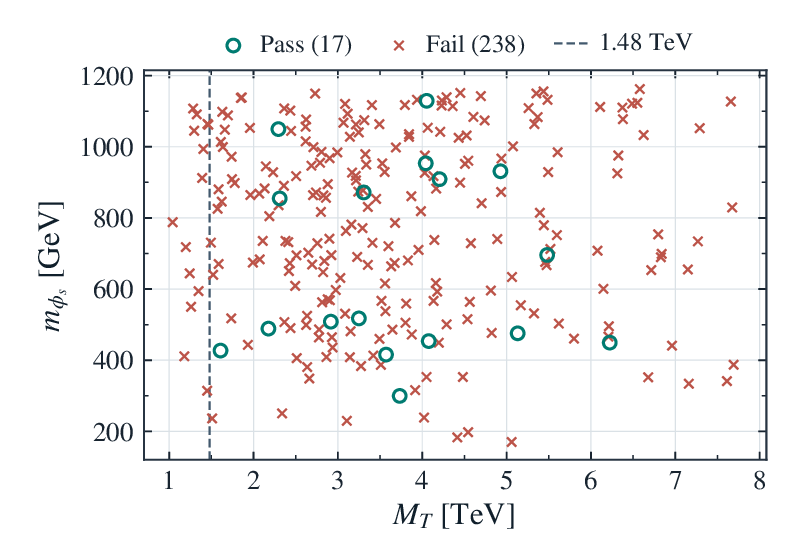}\hfill
\includegraphics[width=.496\linewidth]{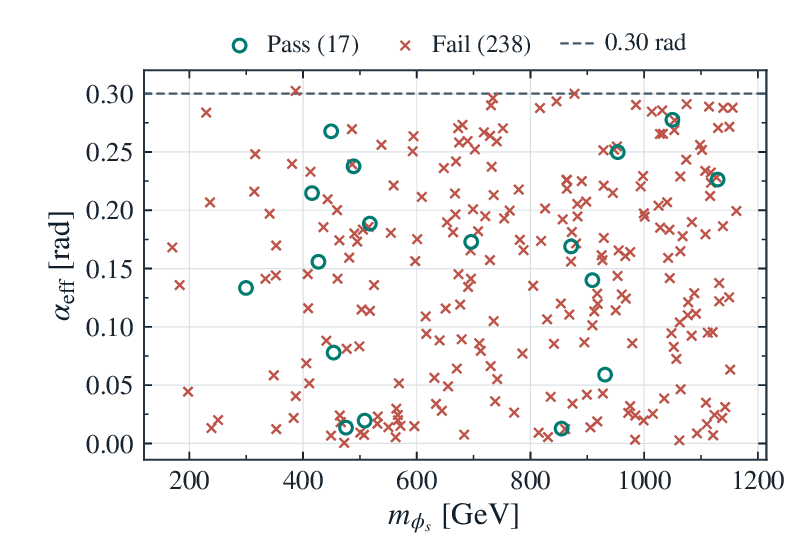}
\caption{Left, $m_{\phi_s}$ versus $M_T$. Right, $\alpha_{\rm eff}$ versus $m_{\phi_s}$. The open circles satisfy the eight conditions of Table~\ref{tab:counts} and the crosses fail at least one. The dashed lines indicate the reference values $1.48\TeV$ and $0.30$ rad. The 255 points correspond to the scan with independent $y_t$.}\label{fig:masses}
\end{figure}

The results are summarized in Table~\ref{tab:counts}. The two plots in Fig.~\ref{fig:masses} show the same scalar masses. The companion mass $m_{\phi_s}$ is an eigenvalue of a three-dimensional mass matrix. It can be smaller than $345\GeV$. In fact, the label $\phi_a$ refers to the $a_0$ component and gives no information on the mass ordering.

\begin{figure}[htbp]\centering
\includegraphics[width=.496\linewidth]{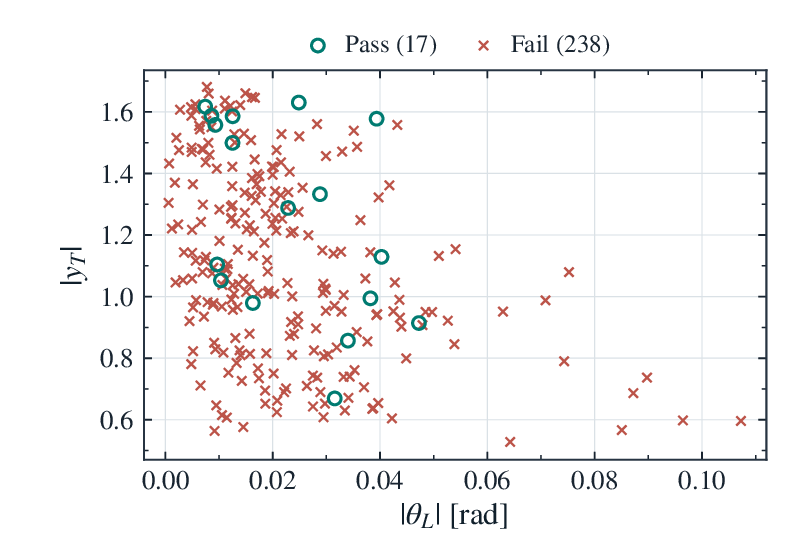}\hfill
\includegraphics[width=.496\linewidth]{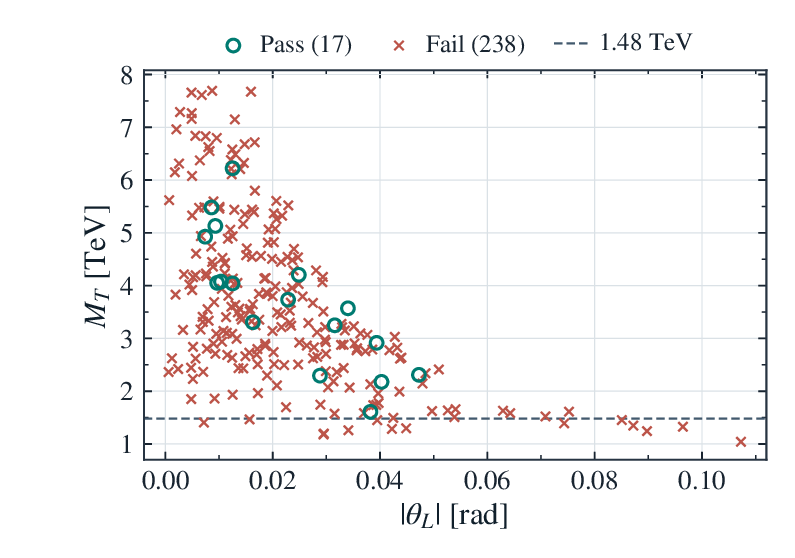}
\caption{The singlet Yukawa coupling $|y_T|$ (left) and the VLQ mass $M_T$ (right) as functions of $|\theta_L|$. The symbols are the same as in Fig.~\ref{fig:masses}. The dashed line is the reference mass for the standard decays.}\label{fig:angles}
\end{figure}

Figure~\ref{fig:angles} shows the dependence of $|y_T|$ and $M_T$ on $|\theta_L|$. For $|D|\gg |a|,|b|,|\mu_T|$, $s_L\simeq|a\mu_T^*+bD^*|/|D|^2$. Since the range of $b$ is fixed in Eq.~\eqref{eq:scan}, points of large $M_T$ tend to have small $|\theta_L|$. In the range of Eq.~\eqref{eq:window}, we find $|\theta_L|\leq0.07084$ and $\Delta T\leq0.04101$. The largest $\chi^2_{\rm EW}$ is 1.165, while $R_Y$ reaches 1.05847. Thus both conditions are satisfied in this sample, although $R_Y$ comes quite close to its upper end.

\subsection{The pseudoscalar coupling and the electron EDM}
\begin{figure}[htbp]\centering
\includegraphics[width=.496\linewidth]{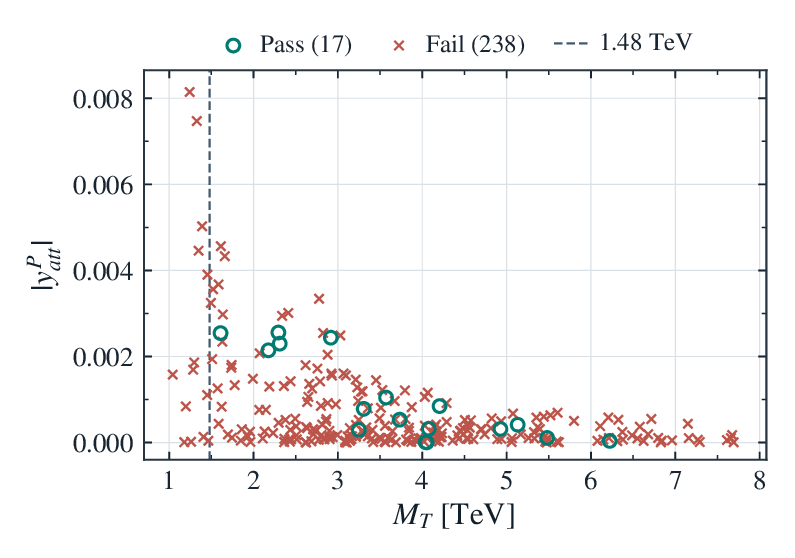}\hfill
\includegraphics[width=.496\linewidth]{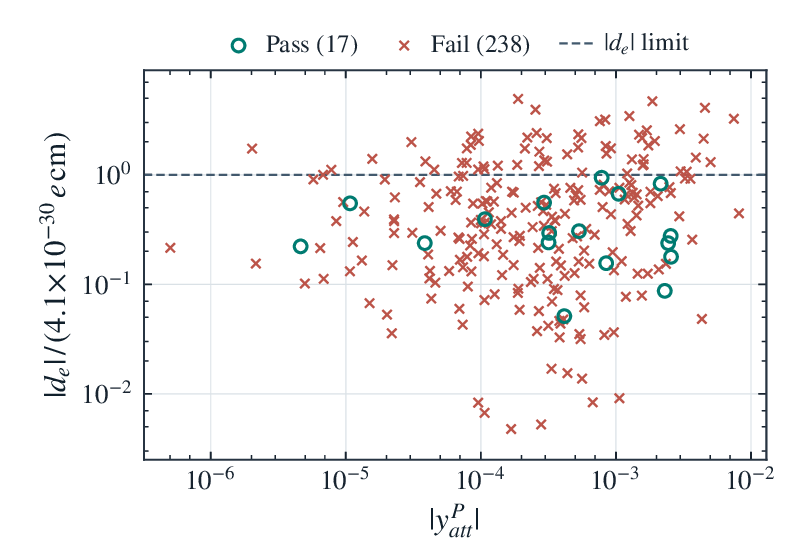}
\caption{Left, $|y^P_{att}|\equiv|\ya|$ for the $345\GeV$ state. Right, the absolute value of the electron EDM divided by its upper limit. The dashed line on the right corresponds to unity. The open circles and crosses have the same meaning as in Fig.~\ref{fig:masses}.}\label{fig:coupling}
\end{figure}

Figure~\ref{fig:coupling} shows our results for $|\ya|$. There are 17 open circles, 14 of which are in the mass range of Eq.~\eqref{eq:window}. Among the 14 points we obtain
\begin{equation}
 1.08\times10^{-5}\leq|\ya|\leq 2.54\times10^{-3} .\label{eq:range}
\end{equation}
These numbers are the smallest and largest values found in our sample. For the point giving the largest value, we have $R_{as}=-0.04876$ and $R_{aa}=0.99876$. Substituting these into Eq.~\eqref{eq:bound} gives
\begin{equation}
 \ya=\underbrace{-2.29\times10^{-5}}_{R_{as}\im z_t}
       +\underbrace{2.567\times10^{-3}}_{R_{aa}\re z_t}
       \simeq 2.544\times10^{-3}.
\end{equation}
The imaginary component of $S$ gives the dominant contribution at this point. The corresponding $d_e$ is $1.13\times10^{-30}\ecm$. The right panel of Fig.~\ref{fig:coupling} shows that a much smaller coupling does not necessarily imply a smaller $|d_e|$. Of the 175 points, 31 fail the EDM condition. All 31 fail the electron EDM test. The neutron and proton estimates are below the respective reference values for all the calculated points.

\subsection{Determining \texorpdfstring{$y_t$}{yt} from the top quark mass}
In the middle numerical column of Table~\ref{tab:counts}, all 14 points satisfying the top mass condition also satisfy the other seven conditions. To study these constraints at fixed top mass, we vary only the real Yukawa coupling $y_t$ for each set of inputs. We determine $y_t$ in the original interval by solving
\begin{equation}
 \sigma_{\min}[\mathcal M(y_t)]=172.1\GeV,\qquad 0.95\leq y_t\leq1.10 ,
\end{equation}
where $\sigma_{\min}$ denotes the smaller singular value. We recalculate both rotation matrices, all the Yukawa couplings and the eight quantities for each solution. One set has no bracketed solution and the previous scalar failure remains. There are 254 solutions, of which the same 175 are in the mass range of interest.

We now find that 30 points fail the electron EDM limit and one further point fails the scalar mixing condition, leaving 144 points. The largest $|\ya|$ is $3.70\times10^{-3}$. For this particular set, changing $y_t$ from 1.04174 to 1.06601 changes $m_t$ from $167.94$ to $172.10\GeV$ and $|\ya|$ from $3.674\times10^{-3}$ to $3.704\times10^{-3}$. Table~\ref{tab:bp} shows the point with the largest $|\ya|$ in each scan.

\begin{table}[htbp]\centering
\caption{Points with the largest $|\ya|$ among those satisfying all eight conditions of Table~\ref{tab:counts} in the mass range of Eq.~\eqref{eq:window}. Angles are in radians.}\label{tab:bp}
\small\setlength{\tabcolsep}{5.8pt}
\begin{tabular}{crrrrrrr}\toprule
 Input &$M_T$&$m_{\phi_s}$&$\theta_L$&$\theta_R$&$10^3|\ya|$&$R_Y$&$10^{30}d_e$\\
 & [TeV]&[GeV]& & & & & [$e\,\mathrm{cm}$]\\\midrule
 $y_t$ & 1.609 & 427.1 & 0.0382 & 0.0974 & 2.544 & 1.0163 & $+1.134$\\
 $m_t$ & 1.585 & 880.3 & 0.0647 & 0.1551 & 3.704 & 1.0478 & $-1.039$\\\bottomrule
\end{tabular}\end{table}
\FloatBarrier

\section{Summary and discussion}\label{sec:last}
In this paper we have considered how a pseudoscalar coupling to the top quark can arise if a complex scalar singlet couples only to an additional vector-like quark. We have shown that the coupling contains a product of the two mixing matrix elements. Consequently the constraints on $M_T$ and $\theta_L$ from the oblique parameters and $\bmm$ alone do not determine the interaction of the $345\GeV$ state with the top quark. The example in Table~\ref{tab:example} illustrates this point directly.

For the parameter ranges considered here we obtained examples with $|\ya|$ of a few times $10^{-3}$. Fixing the top mass allowed us to separate the restriction on the input Yukawa coupling from that on the $CP$-violating combinations entering the electron EDM. As seen in Fig.~\ref{fig:coupling}, an upper limit on the latter cannot simply be read as an upper limit on $|\ya|$. A larger scan would be needed to determine the envelope of the couplings over the input ranges.

The effect of these couplings on the $\ttb$ invariant mass distribution near threshold remains to be determined. A $T$ loop can contribute to gluon fusion even when the coupling to the light mass eigenstate is small. Moreover, for $m_t=172.1\GeV$ the mass chosen here is only $0.8\GeV$ above $2m_t$. A quantitative prediction for this distribution requires both quark loops and the interaction of the final-state top quarks.

\begin{samepage}
\bigskip
\hyphenpenalty=10000 \exhyphenpenalty=10000
\rightskip=0pt plus 1.3em
\noindent\textit{Acknowledgments.}---I would like to express my sincere gratitude to Akio~Sugamoto (Ochanomizu University), Shiro~Komata (The Open University of Japan), So~Katagiri (Ibaraki University), Naoyuki~Haba and Yasuhiro~Shimizu (Osaka Metropolitan University), and Toshifumi~Yamada (Meiji Gakuin University) for their many helpful comments.\par
\end{samepage}

\appendix

\section{Scalar potential and choice of the vacuum}\label{app:scalar}
Putting $X_H=H^\dagger H$, we use the following scalar potential,
\begin{align}
 V={}&-\mu_H^2X_H+\lambda_H X_H^2+m_S^2|S|^2+\lambda_S|S|^4+\kappa X_H|S|^2\notag\\
 &+\bigg[b_1S+\frac{b_2}{2}S^2+\frac{b_3}{6}S^3+b_4S|S|^2
 +\frac{b_5}{24}S^4+\frac{b_6}{2}S^2|S|^2\notag\\
 &\hspace{14mm}+b_7SX_H+\frac{b_8}{2}S^2X_H+\mathrm{h.c.}\bigg].\label{eq:V}
\end{align}
All $b_i$ may be complex. With $S=u e^{i\varphi}$ the quartic terms are $V_4=\lambda_H X_H^2+K X_Hu^2+A_S u^4$, where
\begin{equation}
 A_S=\lambda_S+\tfrac1{12}\re(b_5e^{4i\varphi})+\re(b_6e^{2i\varphi}),
 \qquad K=\kappa+\re(b_8e^{2i\varphi}).
\end{equation}
For every $\varphi$ we impose $\lambda_H>0$, $A_S>0$ and $K+2\sqrt{\lambda_H A_S}>0$. For $K<0$ the last condition reduces to $4\lambda_H A_S-K^2>0$. We check the extrema of the corresponding trigonometric polynomials as well as the boundaries of the intervals. We also require the Hessian at the chosen vacuum to be positive definite. These conditions give strict boundedness of the quartic part and a local minimum at tree level.

Writing $u_i=\re b_i$ and $v_i=\im b_i$, the $a_0$ tadpole condition gives
\begin{equation}
 \sqrt2 v_1=-fv_2-\frac{f^2}{2\sqrt2}(v_3+2v_4)
 -f^3\left(\frac{v_5}{12}+\frac{v_6}{2}\right)
 -\frac{v^2v_7}{\sqrt2}-\frac{fv^2v_8}{2} .
\end{equation}
The other two tadpoles fix $\mu_H^2$ and $m_S^2+u_2$. We solve $\det(\mathcal M_\phi^2-m^2{\bf1})=0$ for both $m=125\GeV$ and $345\GeV$, taking $\lambda_H$ and $m_S^2-u_2$ as the remaining unknowns. In particular, the off-diagonal entries satisfy
\begin{align}
 (\mathcal M_\phi^2)_{ha}&=-v(\sqrt2v_7+fv_8),\\
 (\mathcal M_\phi^2)_{sa}&=-v_2-\tfrac{f}{\sqrt2}(v_3+2v_4)
 -f^2(v_5/4+3v_6/2)-v^2v_8/2 .
\end{align}
When several solutions are found with positive masses and the designated $a_0$ fraction, we give priority to boundedness, then to larger $R_{aa}^2$ and finally to larger $R_{1h}^2$. Each solution corresponds to a choice of coefficients in Eq.~\eqref{eq:V}.

In Table~\ref{tab:inputs}, $r_f=2000\GeV/f$. This choice compensates the explicit powers of $f$ in the singlet curvature $D_s=(\mathcal M_\phi^2)_{ss}$,
\begin{equation}
 D_s=2(\lambda_S+u_5/12+u_6)f^2+\sqrt2 f(u_3/4+3u_4/2)
 -\frac{\sqrt2 u_1}{f}-\frac{u_7v^2}{\sqrt2 f}.
\end{equation}
We draw $\alpha_0$ uniformly in $[-0.30,0.30]$ rad and set
\begin{equation}
 \kappa=\frac{(D_s-m_{h_{125}}^2)\tan\alpha_0}{vf}-u_8-\frac{\sqrt2u_7}{f}.
\end{equation}
This parametrization gives the desired mixing in the real two-state limit. For complex coefficients we apply the condition on $\alpha_{\rm eff}$ only after diagonalization.
\begin{table}[htbp]\centering\small
\caption{Scalar inputs for a given $f$. The unit for each component of $b_i$ is $\mathrm{GeV}^{d_i}$. A dash denotes a quantity fixed by the equations for the vacuum and masses.}\label{tab:inputs}
\begin{tabular}{cccc}\toprule
 & $d_i$ & $\re b_i$ & $\im b_i$\\\midrule
$b_1$ & 3 & $[-10^7,10^7]/r_f$ & ---\\
$b_2$ & 2 & --- & $[-800,800]$\\
$b_3$ & 1 & $[-15,15]r_f$ & $[-2,2]r_f$\\
$b_4$ & 1 & $[-5,5]r_f$ & $[-2,2]r_f$\\
$b_5$ & 0 & $[-0.010,0.010]r_f^2$ & $[-0.001,0.001]r_f^2$\\
$b_6$ & 0 & $[-0.003,0.003]r_f^2$ & $[-0.001,0.001]r_f^2$\\
$b_7$ & 1 & $[-10,10]$ & $[-1,1]$\\
$b_8$ & 0 & $[-0.005,0.005]r_f$ & $[-0.001,0.001]r_f$\\\midrule
$\lambda_S$ & 0 & $[0.005,0.16]r_f^2$ & 0\\\bottomrule
\end{tabular}
\end{table}
\FloatBarrier

\section{Loop functions and QCD evolution}\label{app:loop}
\subsection{The short-distance function for \texorpdfstring{$\bmm$}{Bs → μ+μ−}}
In the normalization $C_{10}=-Y/s_W^2$ the functions in Eqs.~\eqref{eq:Yloop} and \eqref{eq:RY} are~\cite{IL,picek}
\begin{align}
 Y_0(x)&=\frac{x}{8}\left(\frac{x-4}{x-1}+\frac{3x\ln x}{(x-1)^2}\right),
 &R_Z(x)&=\frac18\left(x-\frac{2x\ln x}{x-1}\right),\\
 \mathcal C_Z(x,y)&=\frac{y^2(x-1)\ln y/(y-1)-x^2(y-1)\ln x/(x-1)}{4(y-x)} .\label{eq:CZ}
\end{align}
In particular, ${\cal C}_Z(x,x)=2R_Z(x)$, and $R_Y=1$ for equal masses in the loop or for $s_L=0$. For comparison, using $\bar m_t=163\GeV$, $M_T=1\TeV$ and $\theta_L=0.10$ gives $R_Y=1.08779$. The charged-current weights alone do not reproduce this result.

For completeness, let $P_s$ and $S_s$ denote the normalized pseudoscalar and scalar decay amplitudes, including the relative phase-space factor in $S_s$. With $y_s=\Delta\Gamma_s/(2\Gamma_s)$ the time-integrated rate satisfies~\cite{Buras}
\begin{equation}
 \frac{\overline{\mathcal B}(\bmm)}{\overline{\mathcal B}(\bmm)_{\rm SM}}
 =\frac{1+y_s{\cal A}_{\Delta\Gamma}}{1+y_s}
 \left(|P_s|^2+|S_s|^2\right).
\end{equation}
In our approximation $P_s=Y/Y_0(x_t)$, $S_s=0$ and ${\cal A}_{\Delta\Gamma}=1$. Thus the lifetime factor cancels. This also indicates where further contributions would enter if the scalar amplitudes were appreciable. For a variable SM normalization $b_s$, the quantity minimized to obtain Eq.~\eqref{eq:flimit} is
\begin{equation}
 \chi^2(R,b_s)=\frac{(Rb_s-E)^2}{\sigma_E^2}+\frac{(b_s-B_{\rm SM})^2}{\sigma_B^2},
 \qquad \widehat b_s=\frac{RE\sigma_B^2+B_{\rm SM}\sigma_E^2}{R^2\sigma_B^2+\sigma_E^2}.
\end{equation}
We substitute $R=R_Y$ and take $\sigma_B=0.14$. The normalization uncertainty is consequently multiplied by $R_Y$ in the denominator of Eq.~\eqref{eq:flimit}.

\subsection{The \texorpdfstring{$Z\gamma$}{Zγ} contribution}
For the conventions of Eq.~\eqref{eq:BZ}, the $Z\gamma$ term is written as~\cite{AbeBZ,Hamaguchi}
\begin{equation}
 \frac{d_f^{Z\gamma}}{e}=-\frac{\alpha N_cQ_F}{16\pi^3s_W^2c_W^2}
 \frac{m_f}{v}\left(\frac{T_3^f}{2}-Q_fs_W^2\right)
 ({\cal A}_{\rm d}+{\cal A}_{\rm nd}).
\end{equation}
We take $s_W^2=0.23122$ for these vertices and $c_W^2=1-s_W^2$. Let $a_k=m_k^2$ and $b_Z=M_Z^2$. The diagonal term is
\begin{equation}
 {\cal A}_{\rm d}=\sum_{k,i}\frac{R_{kh}\im(Y_k)_{ii}}{m_i}
 \left(\frac{X_{ii}}4-Q_Fs_W^2\right)
 \frac{a_kF_1(m_i^2/a_k)-b_ZF_1(m_i^2/b_Z)}{a_k-b_Z}.
\end{equation}
Defining $J_{k,t}=\im[X_{tT}(Y_k)_{Tt}]$ and $J_{k,T}=\im[X_{Tt}(Y_k)_{tT}]$, we have
\begin{align}
 {\cal A}_{\rm nd}&=\frac12\sum_k R_{kh}\int_0^1 dx\,
 [xm_tJ_{k,t}+(1-x)M_TJ_{k,T}]\, I_k(x),\\
 I_k(x)&=\int_0^\infty\frac{s\,ds}
 {(s+a_k)(s+b_Z)[xm_t^2+(1-x)M_T^2+x(1-x)s]}.
\end{align}
The same expression applies to the light quark EDMs with the appropriate charges and weak isospins.

\subsection{The nucleon matrix elements}
We put $\mathbf C_q=(d_q/(eQ_qm_q),\widetilde d_q/m_q,w/g_s)^T$. Within an interval with $n_f$ active flavors the solution at leading order is~\cite{Brod,QCD}
\begin{align}
 \mathbf C_q(\mu_l)&=\exp\left[\frac{\gamma_0^T}{2\beta_0}
 \ln\frac{\alpha_s(\mu_h)}{\alpha_s(\mu_l)}\right]\mathbf C_q(\mu_h),
 &\beta_0&=11-2n_f/3,\\
 \gamma_0^T&=\begin{pmatrix}32/3&32/3&0\\0&28/3&-6\\0&0&14+4n_f/3\end{pmatrix}.
\end{align}
We take $\alpha_s(M_Z)=0.1181$, integrate out $b$ at $4.18\GeV$ and $c$ at $2\GeV$ including their CEDM threshold terms~\cite{GH}. The three-flavor estimates at $2\GeV$ are~\cite{PQ}
\begin{align}
 \frac{d_n}{e}&=-0.18\frac{d_u}{e}+0.73\frac{d_d}{e}
 +0.10\widetilde d_u+0.20\widetilde d_d+(0.023\GeV)w,\\
 \frac{d_p}{e}&=0.73\frac{d_u}{e}-0.18\frac{d_d}{e}
 -0.40\widetilde d_u-0.049\widetilde d_d-(0.033\GeV)w .
\end{align}
The coefficients multiplying $w$ are particularly uncertain. We have used $1\ \mathrm{GeV}^{-1}=1.97327\times10^{-14}\,\mathrm{cm}$.
\FloatBarrier
\clearpage
\section{One-loop dipoles and a check on the two-loop result}\label{app:dip}
\subsection{The dipole moments of the heavy quarks}
\begin{figure}[htbp]\centering
\includegraphics[width=.90\linewidth]{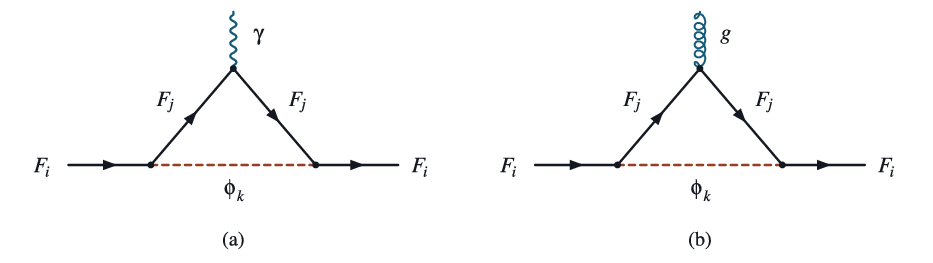}
\caption{Neutral-scalar contribution to (a) the EDM and (b) the CEDM of a heavy quark. The two Yukawa vertices may change the quark flavor.}\label{fig:heavy}
\end{figure}

In Fig.~\ref{fig:dipoles} the external fermion was a light fermion. If the external particle is $t$ or $T$, the neutral scalar can generate a dipole at one loop, as shown in Fig.~\ref{fig:heavy}. For an external $F_i$, the chirality flip on the internal line gives a factor $m_j$. Combining the two fermion denominators with the scalar denominator and expanding to first order in the momentum of the gauge boson, we obtain
\begin{align}
 \Delta_{ijk}(x)&=(1-x)m_k^2+xm_j^2-x(1-x)m_i^2-i0,\notag\\
 \widetilde d_i^{(1)}&=\frac{1}{16\pi^2}\sum_{j,k}m_j
 \im[(Y_k)_{ij}(Y_k)_{ji}]\,\re\int_0^1\frac{x^2\,dx}{\Delta_{ijk}(x)},\\
 \frac{d_i^{(1)}}{e}&=\frac23\widetilde d_i^{(1)}\qquad (i=t,T).
\end{align}
The last relation follows because the scalar is neutral and both internal quarks have the same electric charge. Here the real part of the integral selects the dispersive part. We show these expressions to clarify the relation between the two dipoles. We use Eq.~\eqref{eq:w} directly for $w$.
\subsection{The photon contribution to the electron EDM}
As a numerical check we use the last row of Table~\ref{tab:example}. We take $h_{125}=h_0\cos\alpha-s_0\sin\alpha$, $\phi_s=h_0\sin\alpha+s_0\cos\alpha$, $m_{\phi_s}=600\GeV$ and $\phi_a=a_0$. With $z_i=(Y_{s_0})_{ii}$ Eq.~\eqref{eq:BZ} reduces to
\begin{equation}
 \frac{d_e^\gamma}{e}=\frac{\alpha_{\rm em}m_e}{12\pi^3v}
 \frac{\sin2\alpha}{2}\sum_{i=t,T}\frac{\im z_i}{m_i}
 \left[F_1\!\left(\frac{m_i^2}{m_{\phi_s}^2}\right)
 -F_1\!\left(\frac{m_i^2}{m_{h_{125}}^2}\right)\right].
\end{equation}
For $\alpha=0$, 0.005, 0.010 and 0.050 rad we obtain $|d_e^\gamma|=(0,0.7003,1.4004,6.9910)\times10^{-30}\ecm$, respectively. Only the last value exceeds the bound in Eq.~\eqref{eq:limits}. The pseudoscalar coupling to $a_0$ is unchanged in these four examples. In the main scan we include the $Z\gamma$ terms as well.
\FloatBarrier
\clearpage
\phantomsection
\pdfbookmark[1]{AI Use Disclosure}{aideclaration}
\section*{AI Use Disclosure}
I used OpenAI's ChatGPT (\mbox{GPT-6.3 Astra Pro}) to assist with manuscript preparation, literature searches, and the preparation of figures. I reviewed and verified the text, references, and figures. I take full responsibility for the scientific content of this paper.\par

\phantomsection
\pdfbookmark[1]{References}{reflist}


\begin{thebibliography}{99}
\renewcommand{\baselinestretch}{1.01}\small
\setlength{\itemsep}{4pt plus 1pt minus 1pt}
\bibitem{CMSth} CMS Collaboration, ``Observation of a pseudoscalar excess at the top quark pair production threshold,'' Rep. Prog. Phys. \textbf{88}, 087801 (2025), \arxiv{2503.22382}{hep-ex}.
\bibitem{ATLASth} ATLAS Collaboration, ``Observation of a cross-section enhancement near the $\ttb$ production threshold in $\sqrt{s}=13\TeV$ $pp$ collisions with the ATLAS detector,'' Rep. Prog. Phys. \textbf{89}, 057801 (2026), \arxiv{2601.11780}{hep-ex}.
\bibitem{YM} Y. Matsuoka, ``Possible mixing between elementary and bound state fields in the $\ttb$ production excess at the LHC,'' Eur. Phys. J. C \textbf{86}, 418 (2026), \arxiv{2510.16828}{hep-ph}.
\bibitem{Dolan} M. J. Dolan, J. L. Hewett, M. Kr\"amer and T. G. Rizzo, ``Simplified models for Higgs physics: Singlet scalar and vector-like quark phenomenology,'' JHEP \textbf{07}, 039 (2016), \arxiv{1601.07208}{hep-ph}.
\bibitem{Multi} E. Bernreuther and B. A. Dobrescu, ``Multi-top signals of vectorlike quarks at the LHC,'' JHEP \textbf{12}, 047 (2025), \arxiv{2508.14960}{hep-ph}.
\bibitem{interference} A. Djouadi and J. Ellis, ``A pseudoscalar Higgs boson interfering with toponium: a QCD analysis of $gg\to A\to t\bar t$ near threshold,'' \arxiv{2611.27704}{hep-ph}.
\bibitem{chen} C.-Y. Chen, S. Dawson and E. Furlan, ``Vector-like fermions and Higgs effective field theory revisited,'' Phys. Rev. D \textbf{96}, 015006 (2017), \arxiv{1703.06134}{hep-ph}.
\bibitem{belfatto} B. Belfatto and S. Trifinopoulos, ``Cabibbo angle anomalies and oblique corrections: The remarkable role of the vectorlike quark doublet,'' Phys. Rev. D \textbf{108}, 035022 (2023), \arxiv{2302.14097}{hep-ph}.
\bibitem{PDG} F. Takahashi et al. [Particle Data Group], ``Review of Particle Physics,'' Int. J. Mod. Phys. A \textbf{41}, 2630011 (2026), \href{https://pdg.lbl.gov/2026/reviews/rpp2026-rev-standard-model.pdf}{Table 10.8} and \href{https://pdg.lbl.gov/2026/tables/rpp2026-sum-quarks.pdf}{Quarks, p.~2}.
\bibitem{IL} T. Inami and C. S. Lim, ``Effects of superheavy quarks and leptons in low-energy weak processes $K_L\to\mu\bar\mu$, $K^+\to\pi^+\nu\bar\nu$ and $K^0\leftrightarrow\bar K^0$,'' \href{https://doi.org/10.1143/PTP.65.297}{Prog. Theor. Phys. \textbf{65}, 297 (1981)}, Erratum \textbf{65}, 1772 (1981).
\bibitem{picek} I. Picek and B. Radov\v{c}i\'{c}, ``Nondecoupling of a terascale isosinglet quark and rare $K$ and $B$ decays,'' Phys. Rev. D \textbf{78}, 015014 (2008), \arxiv{0804.2216}{hep-ph}.
\bibitem{GR} N. Gubernari, M. Reboud, D. van Dyk and J. Virto, ``Improved theory predictions and global analysis of exclusive $b\to s\mu^+\mu^-$ processes,'' JHEP \textbf{09}, 133 (2022), \arxiv{2206.03797}{hep-ph}.
\bibitem{Kstar} R. Aaij et al. [LHCb Collaboration], ``Comprehensive analysis of the $B^0\to K^{*0}\mu^+\mu^-$ decay,'' Phys. Rev. Lett. \textbf{137}, 021802 (2026), \arxiv{2512.18053}{hep-ex}.
\bibitem{Kmu} R. Aaij et al. [LHCb Collaboration], ``Differential branching fractions and isospin asymmetries of $B\to K^{(*)}\mu^+\mu^-$ decays,'' JHEP \textbf{06}, 133 (2014), \arxiv{1403.8044}{hep-ex}.
\bibitem{HP} W. G. Parrott, C. Bouchard and C. T. H. Davies [HPQCD Collaboration], ``Standard Model predictions for $B\to K\ell^+\ell^-$, $B\to K\ell_1^-\ell_2^+$ and $B\to K\nu\bar\nu$ using form factors from $N_f=2+1+1$ lattice QCD,'' Phys. Rev. D \textbf{107}, 014511 (2023), Erratum \href{https://doi.org/10.1103/PhysRevD.107.119903}{\textbf{107}, 119903 (2023)}, Table III of \arxiv{2207.13371}{hep-ph}.
\bibitem{Belle} I. Adachi et al. [Belle II Collaboration], ``Evidence for $B^+\to K^+\nu\bar\nu$ decays,'' Phys. Rev. D \textbf{109}, 112006 (2024), \arxiv{2311.14647}{hep-ex}.
\bibitem{Buras} A. J. Buras, R. Fleischer, J. Girrbach and R. Knegjens, ``Probing new physics with the $B_s\to\mu^+\mu^-$ time-dependent rate,'' JHEP \textbf{07}, 077 (2013), \arxiv{1303.3820}{hep-ph}.
\bibitem{LHCb} R. Aaij et al. [LHCb Collaboration], ``Evidence for the decay $B^0\to\mu^+\mu^-$ and improved measurements of the decay $\bmm$,'' \arxiv{2611.00230}{hep-ex}.
\bibitem{Beneke} M. Beneke, C. Bobeth and R. Szafron, ``Power-enhanced leading-logarithmic QED corrections to $B_q\to\mu^+\mu^-$,'' JHEP \textbf{10}, 232 (2019), \arxiv{1908.07011}{hep-ph}.
\bibitem{BZ} S. M. Barr and A. Zee, ``Electric dipole moment of the electron and of the neutron,'' \href{https://doi.org/10.1103/PhysRevLett.65.21}{Phys. Rev. Lett. \textbf{65}, 21 (1990)}, Erratum \textbf{65}, 2920 (1990).
\bibitem{Brod} J. Brod, U. Haisch and J. Zupan, ``Constraints on CP-violating Higgs couplings to the third generation,'' JHEP \textbf{11}, 180 (2013), \arxiv{1310.1385}{hep-ph}.
\bibitem{AbeBZ} T. Abe, J. Hisano, T. Kitahara and K. Tobioka, ``Gauge invariant Barr--Zee type contributions to fermionic EDMs in the two-Higgs doublet models,'' JHEP \textbf{01}, 106 (2014), \arxiv{1311.4704}{hep-ph}.
\bibitem{Hamaguchi} K. Hamaguchi, N. Nagata, G. Osaki and S.-Y. Tseng, ``Probing new physics in the vector-like lepton model by lepton electric dipole moments,'' JHEP \textbf{01}, 100 (2023), \arxiv{2211.16800}{hep-ph}.
\bibitem{Weinberg} S. Weinberg, ``Larger Higgs-boson-exchange terms in the neutron electric dipole moment,'' \href{https://doi.org/10.1103/PhysRevLett.63.2333}{Phys. Rev. Lett. \textbf{63}, 2333 (1989)}.
\bibitem{AbeW} T. Abe, J. Hisano and R. Nagai, ``Model independent evaluation of the Wilson coefficient of the Weinberg operator in QCD,'' JHEP \textbf{03}, 175 (2018), \arxiv{1712.09503}{hep-ph}.
\bibitem{QCD} J. Hisano, K. Tsumura and M. J. S. Yang, ``QCD corrections to neutron electric dipole moment from dimension-six four-quark operators,'' Phys. Lett. B \textbf{713}, 473 (2012), \arxiv{1205.2212}{hep-ph}.
\bibitem{GH} M. Gorbahn and U. Haisch, ``Searching for $t\to c(u)h$ with dipole moments,'' JHEP \textbf{06}, 033 (2014), \arxiv{1404.4873}{hep-ph}.
\bibitem{PQ} K. Kaneta, N. Nagata, K. A. Olive, M. Pospelov and L. Velasco-Sevilla, ``Quantifying limits on CP violating phases from EDMs in supersymmetry,'' JHEP \textbf{03}, 250 (2023), \arxiv{2303.02822}{hep-ph}.
\bibitem{proton} B. K. Sahoo, ``Improved limits on the hadronic and semi-hadronic CP violating parameters and role of a dark force carrier in the electric dipole moment of $^{199}$Hg,'' Phys. Rev. D \textbf{95}, 013002 (2017), \arxiv{1612.09371}{physics.atom-ph}.
\bibitem{neutron} C. Abel et al., ``Measurement of the permanent electric dipole moment of the neutron,'' Phys. Rev. Lett. \textbf{124}, 081803 (2020), \arxiv{2001.11966}{hep-ex}.
\bibitem{electron} T. S. Roussy et al., ``A new bound on the electron's electric dipole moment,'' Science \textbf{381}, 46 (2023), \arxiv{2212.11841}{physics.atom-ph}.
\bibitem{ATLAStop} ATLAS Collaboration, ``Combination of Higgs boson measurements at $\sqrt{s}=13\TeV$ and their interpretations by the ATLAS experiment,'' Table 5, \arxiv{2608.07332}{hep-ex}.
\bibitem{CMST} CMS Collaboration, ``Search for pair production of vector-like quarks in leptonic final states in proton-proton collisions at $\sqrt{s}=13\TeV$,'' JHEP \textbf{07}, 020 (2023), \arxiv{2209.07327}{hep-ex}.
\end{thebibliography}
\end{document}